\PassOptionsToPackage{unicode}{hyperref}
\PassOptionsToPackage{hyphens}{url}
\PassOptionsToPackage{dvipsnames,svgnames,x11names}{xcolor}
\documentclass[
  11pt,
]{article}
\usepackage{xcolor}
\usepackage[margin=2.5cm]{geometry}
\usepackage{amsmath,amssymb}
\usepackage{iftex}
\ifPDFTeX
  \usepackage[T1]{fontenc}
  \usepackage[utf8]{inputenc}
  \usepackage{textcomp} 
  \DeclareUnicodeCharacter{2032}{\ensuremath{{}^{\prime}}}
\else 
  \usepackage{unicode-math} 
  \defaultfontfeatures{Scale=MatchLowercase}
  \defaultfontfeatures[\rmfamily]{Ligatures=TeX,Scale=1}
\fi
\usepackage{lmodern}
\ifPDFTeX\else
  \AtBeginDocument{\begingroup\lccode`\~="2032 \lowercase{\endgroup
    \let\umprimeactive~\def~}{\ifmmode\expandafter\umprimeactive\else\ensuremath{{}^{\prime}}\fi}%
    \catcode"2032=\active}
\fi
\IfFileExists{upquote.sty}{\usepackage{upquote}}{}
\IfFileExists{microtype.sty}{
  \usepackage[]{microtype}
  \UseMicrotypeSet[protrusion]{basicmath} 
}{}
\makeatletter
\@ifundefined{KOMAClassName}{
  \IfFileExists{parskip.sty}{%
    \usepackage{parskip}
  }{
    \setlength{\parindent}{0pt}
    \setlength{\parskip}{6pt plus 2pt minus 1pt}}
}{
  \KOMAoptions{parskip=half}}
\makeatother
\usepackage{booktabs,array}
\usepackage{calc} 
\usepackage{graphicx}
\makeatletter
\newsavebox\pandoc@box
\newcommand*\pandocbounded[1]{
  \sbox\pandoc@box{#1}%
  \Gscale@div\@tempa{\textheight}{\dimexpr\ht\pandoc@box+\dp\pandoc@box\relax}%
  \Gscale@div\@tempb{\linewidth}{\wd\pandoc@box}%
  \ifdim\@tempb\p@<\@tempa\p@\let\@tempa\@tempb\fi
  \ifdim\@tempa\p@<\p@\scalebox{\@tempa}{\usebox\pandoc@box}%
  \else\usebox{\pandoc@box}%
  \fi%
}
\def\fps@figure{htbp}
\makeatother
\providecommand{\tightlist}{%
  \setlength{\itemsep}{0pt}\setlength{\parskip}{0pt}}
\usepackage{bookmark}
\IfFileExists{xurl.sty}{\usepackage{xurl}}{} 
\hypersetup{
  pdftitle={Exact O(U\textasciicircum 2) N-dependence of the square-lattice SU(N) Hubbard model at fixed per-flavor density},
  pdfauthor={Jung-Shen Kao},
  colorlinks=true,
  linkcolor={Maroon},
  filecolor={Maroon},
  citecolor={Blue},
  urlcolor={Blue},
  pdfcreator={LaTeX via pandoc}}

\title{Exact \(O(U^2)\) N-dependence of the square-lattice SU(N) Hubbard model
at fixed per-flavor density}
\author{Jung-Shen Kao\\
  \normalsize Tübingen, Germany\\
  \small \href{mailto:jungshenkao@gmail.com}{jungshenkao@gmail.com}\quad
  \href{https://orcid.org/0009-0006-2687-0487}{ORCID~0009-0006-2687-0487}}
\date{}

\begin{document}
\maketitle
\begin{abstract}
How does the number of flavors \(N\) change correlations in the SU(N)
Hubbard model when the density per flavor is held fixed, so that all
\(N\)-dependence comes from the interaction? On the two-dimensional
square lattice we answer this exactly at weak coupling for the on-site
inter-flavor pair correlator \(D\) and the uniform flavor (adjoint)
susceptibility. Both are independent of \(N\) at \(O(U)\). At \(O(U^2)\)
their coefficients are affine in \(N\), with closed forms tabulated over
fillings and temperatures. Across the benchmark grid, increasing \(N\)
at small \(U\) raises \(D\) and lowers the normalized susceptibility. At
low temperature the susceptibility coefficient splits into comparable
quasiparticle-mass and same-flavor exchange parts, extending a
continuum Fermi-liquid decomposition to the lattice. We use the
coefficients as benchmarks. Standard SU(N) two-particle self-consistent
(TPSC) theory has no \(N\)-dependence at this order, and a compatibility
number shows when changing only its pair-correlator ansatz cannot fix
both coefficients. Single-site dynamical mean-field theory has the
correct signs but keeps only the local parts, although a two-particle
estimate of \(D\) recovers the full coefficient. At \(U/t=3\)
and \(T/t=0.25\), we compare the \(N=2\to3\) change in the normalized
flavor susceptibility against determinant quantum Monte Carlo (DQMC)
near \(n_\sigma=1/3\), at measured densities and two finite
imaginary-time steps. With the DQMC pair correlator as input, TPSC
predicts a more negative change. The discrepancy is 7.31 and 10.08
estimated standard errors on the periodic \(8\times8\) lattice and
1.95 and 1.64 on \(12\times12\) at the same two time steps. The DQMC
central change switches sign between sizes at both steps.
\end{abstract}

\section{Introduction}\label{introduction}

In an SU(N)-symmetric lattice model the number of flavors enters in two
ways: through the total density, and through the number of other
flavors with which a given particle interacts. Holding the density per
flavor \(n_\sigma\) fixed removes the density route. The
non-interacting system is then \(N\) identical copies, and all remaining
N-dependence comes from the interaction.

This paper gives the exact weak-coupling form of that remaining
N-dependence for two quantities of the two-dimensional square-lattice
SU(N) Hubbard model: the on-site inter-flavor pair correlator
\(D=\langle n_{i\sigma}n_{i\tau}\rangle\) (\(\sigma\neq\tau\)) and the
uniform static adjoint (flavor) susceptibility \(\chi_{\rm adj}\). At
fixed \(n_\sigma\) the \(O(U)\) terms of both are independent of \(N\);
N-dependence enters at \(O(U^2)\), where both coefficients are affine in
\(N\) (Sec.~3):
\begin{subequations}\label{eq:weak-expansions}
\begin{align}
D&=n_\sigma^2-US_2+U^2\big[(N-2)S_3+D_2\big]+O(U^3),\\
\frac{\chi_{\rm adj}}{\chi_{\rm adj,free}}&=1+Ua_0+U^2\big[(N-1)s_\chi+c_\chi\big]+O(U^3).
\end{align}
\end{subequations}
The N-coefficients have closed forms. On the benchmark grid in
Sec.~4, \(S_3>0\) and \(s_\chi<0\). At \(T\to0\) we further split \(s_\chi\)
into a quasiparticle-mass part and a same-flavor exchange part (Sec.~5).

To our knowledge, the \(O(U^2)\) N-coefficients of the double occupancy
and of the flavor (adjoint) susceptibility of the lattice SU(N) Hubbard
model at fixed density per flavor have not been given as explicit
functions of \(N\). Related explicit degeneracy factors occur in the
second-order mass and exchange contributions to the flavor response of
the continuum SU(N) Fermi liquid {[}1{]}, in continuum energy expansions
{[}2, 3{]} (the third-order ring energy of the two-dimensional gas
{[}2{]} and a term of the fourth-order dilute-gas expansion {[}3{]}), in
the weak-coupling specific heat and Wilson ratio of the
particle--hole-symmetric N-fold Anderson impurity {[}4{]}, in local
self-energy expressions for degenerate lattice models {[}5--7{]}, and
in the second-order ground-state energy of the one-dimensional
multicomponent Hubbard model, where the flavor factor is the ordered
pair count \(N(N-1)\) {[}8{]} (the component count in that reference is
denoted by \(\kappa\)). Fermi-liquid and perturbative treatments of orbital
degeneracy also exist for the \(J=5/2\) periodic Anderson model {[}9{]}
and for transition metals {[}10{]}. For the square-lattice Hubbard
model, Ref. {[}11, Fig.~4{]} gives an SU(6) equation of state. In
cold-atom experiments on a weak three-dimensional cubic lattice, Ref.
{[}12{]} reported deviations of the equation of state from a
noninteracting-gas fit (at \(n_{\rm 3D}d^3\gtrsim1\), where
\(n_{\rm 3D}\) is the total three-dimensional atom density and \(d\) is
the lattice spacing) with an approximate \(N-1\) scaling at fixed
chemical potential, distinct from the fixed-per-flavor two-dimensional
lattice coefficients studied here. For the split of Sec.~5, writing a
lattice susceptibility as a quasiparticle density of states times an
interaction factor, and reading that factor from \(\chi/\gamma\), has
precedents {[}13--16{]}, with an impurity analog in {[}17{]}; what is
specific here is the square lattice, the complete bare \(O(U^2)\) order,
fixed per-flavor density, N-explicit coefficients of the two parts and
their quantitative comparison across fillings.

The coefficients are useful as a benchmark for approximate methods
applied to SU(N) at fixed \(n_\sigma\). The two-particle self-consistent
(TPSC) approach {[}18{]} has been generalized to SU(N) in a 2025 doctoral
thesis {[}19{]}; in that generalization the equations depend on
\(n_\sigma\) but not on \(N\) {[}19, p.~241{]}, and the thesis lists as
an open problem ``whether one can find a better ansatz for
\(\langle\hat n_\sigma\hat n_\tau\rangle\), with an explicit non-trivial
dependence on N'' {[}19, p.~244{]}. Work on SU(N) TPSC is also under way
elsewhere {[}20{]}. We give three applications. Standard SU(N) TPSC gives
zero for both N-coefficients, and a compatibility number \(\kappa\)
constrains N-dependent ansätze within the standard TPSC structure (Sec.~6).
For the standard (impurity/thermodynamic) \(D\) and the uniform static
adjoint susceptibility, single-site DMFT retains the local parts of the
two N-coefficients. Its lattice two-particle D estimator recovers the
full \(S_3\) (Sec.~7). At finite \(U\), we benchmark TPSC supplied with
the DQMC pair correlator on two periodic lattice sizes at measured
densities near \(n_\sigma=1/3\) (Sec.~8). The difference between the
methods depends on lattice size in this comparison.
Section~\ref{discussion-and-outlook} summarizes how the benchmarks can be
applied jointly and discusses their scope and open questions.

Throughout, ``exact'' refers to the \(O(U^2)\) weak-coupling
coefficients of the square-lattice model.

\section{Model and definitions}\label{model-and-definitions}

We consider
\begin{equation}\label{eq:hamiltonian}
H=-t\sum_{\langle ij\rangle,\sigma}\big(c^\dagger_{i\sigma}c_{j\sigma}+{\rm h.c.}\big)+\frac U2\sum_i\sum_{\sigma\neq\tau}n_{i\sigma}n_{i\tau},\qquad
\varepsilon_k=-2t(\cos k_x+\cos k_y),
\end{equation} where \(\langle ij\rangle\) counts each undirected nearest-neighbor
bond once, with \(N\) flavors, a homogeneous SU(N)-symmetric normal
state, and all \(N\) flavors at the same fixed density
\(n_\sigma\equiv n\). We set \(k_B=1\) and measure \(U\) and \(T\) in
units of \(t\) (\(t=1\)); \(\beta=1/T\).

\textbf{Free bubble and moments.} Let \(N_k\) be the number of lattice
sites (equivalently, of momenta \(\mathbf k\) in the Brillouin zone) and
\(\mu_0(n,T)\) the free chemical potential at density \(n\) per flavor
and temperature \(T\). With \(\xi_k=\varepsilon_k-\mu_0(n,T)\), \(f\)
the Fermi function, \(Q=(\mathbf q,i\omega_\ell)\),
\(\omega_\ell=2\pi\ell T\) and
\(\sum_Q\equiv (T/N_k)\sum_{\mathbf q,\ell}\),
\begin{equation}\label{eq:free-bubble}
\chi_0(Q)=-\frac1{N_k}\sum_{\mathbf k}\frac{f(\xi_k)-f(\xi_{k+q})}{i\omega_\ell+\xi_k-\xi_{k+q}}\;\ge0,
\qquad S_p(n,T)\equiv\sum_Q\chi_0(Q)^p,
\end{equation} so \(S_1=n(1-n)\). The free uniform static value is
\(a_0\equiv\chi_0(\mathbf q\to0,0)=N_k^{-1}\sum_{\mathbf k}\beta f(1-f)\),
which tends to the density of states per flavor \(\nu_0\) as \(T\to0\).
Here \(\chi_0\) is per flavor. The conventions used to compare with
Ref.~{[}19{]} are given in Sec.~\ref{standard-sun-tpsc-to-ou2}.

\textbf{Flavor channels and normalization.} In the symmetric state
\(\chi_{\sigma\tau}=\chi_d\delta_{\sigma\tau}+\chi_o(1-\delta_{\sigma\tau})\).
The charge channel is \(\chi_d+(N-1)\chi_o\). In the \(N\times N\)
density-response matrix the traceless subspace has dimension \(N-1\);
the adjoint channel is \[
\chi_{\rm adj}\equiv\chi_d-\chi_o ,
\] the per-flavor response to a traceless field \(\delta\mu_\sigma\)
(\(\sum_\sigma\delta\mu_\sigma=0\)). For the quoted uniform static
ratios, \(\chi_{\rm adj,free}=\chi_0(\mathbf q\to0,0)=a_0\). These
ratios do not depend on the normalization of the flavor channel, and
the relation \(\chi_{\rm sp}=N(N-1)\chi_{\rm adj}\) to the thesis
``spin'' susceptibility {[}19, Eq. A.26{]} is given in Appendix A.

\textbf{Pair correlator.} \(D\equiv\langle n_{i\sigma}n_{i\tau}\rangle\)
for \(\sigma\ne\tau\) (same site). The thesis plots
\(\mathcal D=\tfrac{N(N-1)}2D\); the combinatorial factor is exact, so
all N-dependence beyond it sits in \(D\).

\textbf{N-coefficient.} At fixed \((n,T)\) each \(O(U^2)\) coefficient
below is affine in \(N\). The \(U^2\) coefficient is one half of the
second \(U\) derivative at \(U=0\), taken at fixed \(n\) and \(T\). Its
\emph{N-coefficient} is the slope of that coefficient in \(N\). Fixing
\(n\) (not \(\mu\)) matters: at fixed \(\mu\) the Hartree shift makes
\(n\) itself N-dependent at \(O(U)\), which would give \(D\) a trivial
N-dependence already at linear order.

\section{\texorpdfstring{Exact weak-coupling expansion at fixed
\(n_\sigma\)}{Exact weak-coupling expansion at fixed n\_\textbackslash sigma}}\label{exact-weak-coupling-expansion-at-fixed-n_sigma}

\subsection{Bookkeeping}\label{bookkeeping}

Write \(\delta n_a=n_a-n\). Then
\(H_{\rm int}=\text{const}+Un(N-1)\sum_a\delta n_a+U\sum_{a<b}\delta n_a\delta n_b\).
The linear term is a uniform Hartree shift absorbed into
\(\mu=\mu_0(n,T)+U(N-1)n+\delta\mu\), with
\(\delta\mu=U^2\mu_2+O(U^3)\). Because the exact density is held at
\(n\), \(D=n^2+\langle\delta n_\sigma\delta n_\tau\rangle\) to all
orders. A single insertion of \(U^2\mu_2\) into
\(\langle\delta n_\sigma\delta n_\tau\rangle\) gives a free expectation
in which some flavor appears once, so it vanishes; \(\delta\mu\) enters
\(D\) only at \(O(U^3)\).

\subsection{Pair correlator: flavor
counting}\label{pair-correlator-flavor-counting}

Per-flavor free cumulants are \(\langle\delta n\rangle_0=0\),
\(\langle\delta n\,\delta n\rangle_0=\chi_0\),
\(\langle\delta n\,\delta n\,\delta n\rangle_0=K_3\) with
\(K_3(1,2,3)=G(1,2)G(2,3)G(3,1)+G(1,3)G(3,2)G(2,1)\), where \(G\) is the
free single-flavor Green function and \(1,2,3\) are
space--imaginary-time points. Each of \(\delta n_\sigma(x)\),
\(\delta n_\tau(x)\) must connect to another point of the same flavor.

\begin{itemize}
\tightlist
\item
  \(O(U)\): only the pair \(\{\sigma,\tau\}\) contributes, giving
  \(-US_2\) (flavor count 1).
\item
  \(O(U^2)\), two interaction vertices with flavor pairs:

  \begin{itemize}
  \tightlist
  \item
    \(\{\sigma,\tau\}\{\sigma,\tau\}\): \(U^2D_2\) with
    \(D_2=\tfrac12\int\!\!\int K_{3,\sigma}K_{3,\tau}\), flavor count
    1, independent of \(N\);
  \item
    \(\{\sigma,\rho\}\{\rho,\tau\}\) with \(\rho\notin\{\sigma,\tau\}\)
    (both orderings, canceling the Taylor \(1/2\)): a three-bubble
    chain \(U^2S_3\), flavor count \(N-2\);
  \item
    all other assignments leave some flavor appearing once and vanish;
    second-order self-energy insertions are \(O(U^3)\).
  \end{itemize}
\end{itemize}

Hence \[
D=n^2-US_2+U^2\big[(N-2)S_3+D_2\big]+O(U^3),\qquad \partial_N(\text{coefficient of }U^2)=S_3=\sum_Q\chi_0(Q)^3>0 .
\] \(S_3>0\) because \(\chi_0\ge0\) and \(\chi_0(0,0)=a_0>0\).

Equivalently, from the free energy per site at fixed flavor densities,
\(F\) in Eq.~\eqref{eq:fixed-density-free-energy}, \(D=2[\partial F/\partial U]_{T,\{n_a\}}/[N(N-1)]\). With
\((J-I)_{ab}=1-\delta_{ab}\) the flavor matrix of the interaction, an
\(\ell\)-vertex ring has flavor trace
\({\rm Tr}(J-I)^\ell=(N-1)^\ell+(-1)^\ell(N-1)\): the ordered-pair count
\(N(N-1)\) for \(\ell=2\) and \(N(N-1)(N-2)\) for \(\ell=3\). The other
connected third-order diagrams either carry a single-vertex flavor
(Hartree tadpoles, canceled at fixed \(n\)) or give the N-independent
\(D_2\). So the second-order energy carries only the ordered-pair count,
which the prefactor \(2/[N(N-1)]\) removes from the \(O(U)\) term of
\(D\); the N-dependence of \(D\) starts with the third-order ring, whose
trace \(N(N-1)(N-2)\) leaves the factor \(N-2\) in front of \(S_3\). The
same ring flavor factors appear in continuum ring-diagram calculations,
there together with exchange terms: the third-order spin factor of the
two-dimensional continuum gas is \(g(g-1)(g-3)=g(g-1)(g-2)-g(g-1)\)
{[}2, App., Eq. (35){]}, and \(g(g-1)(g-2)\) terms appear in the
dilute-gas expansion of {[}3{]}. In the one-dimensional multicomponent
Hubbard model the second-order energy carries the pair count
\(N(N-1)\) {[}8, Eq. (2.28){]} and the higher rings are given
at leading order in large \(N\) {[}8, Eq. (2.23){]}, so the
subleading terms of \({\rm Tr}(J-I)^\ell\) that carry the finite-\(N\)
coefficient are not retained there.

Physically, density fluctuations of the \(N-2\) other flavors screen
the \(\sigma\)--\(\tau\) repulsion,
\(U_{\rm eff}\simeq U-(N-2)U^2\chi_0\), so at fixed \(n_\sigma\) a
larger \(N\) gives a larger \(D\).

A cross-check is the flavor-RPA chain, \[
\begin{aligned}
\langle\delta n_\sigma\delta n_\tau\rangle_{\rm RPA}&=\frac1N\sum_Q\left[\frac{\chi_0}{1+(N-1)U\chi_0}-\frac{\chi_0}{1-U\chi_0}\right]\\
&=-US_2+(N-2)U^2S_3-(N^2-3N+3)U^3S_4+\dots ,
\end{aligned}
\] which contains all of the \(O(U^2)\) N-dependence; \(D_2\) is non-RPA
and N-independent.

\subsection{Adjoint susceptibility: second-order free-energy
Hessian}\label{adjoint-susceptibility-second-order-free-energy-hessian}

At fixed flavor densities, the free energy per site to \(O(U^2)\) is
\begin{equation}\label{eq:fixed-density-free-energy}
F(\{n_a\})=\sum_af_0(n_a)+U\sum_{a<b}n_an_b+U^2\sum_{a<b}\varphi(n_a,n_b),\qquad
\varphi(n_a,n_b)=-\tfrac12\sum_Q\chi_0(Q;n_a)\chi_0(Q;n_b),
\end{equation} with \(f_0''=1/a_0\). In real space and imaginary time the same
function is
\(\varphi(n_a,n_b)=-\tfrac12\int_0^\beta d\tau\sum_r\chi_0(r,\tau;n_a)\chi_0(r,\tau;n_b)\),
a sum over the separation \(r\) of the two interaction points. The
traceless (adjoint) eigenvalue of the Hessian
\(\partial^2F/\partial n_a\partial n_b\) of
Eq.~\eqref{eq:fixed-density-free-energy} gives
\begin{equation}\label{eq:adjoint-inverse}
\chi_{\rm adj}^{-1}=\frac1{a_0}-U+U^2\big[(N-1)\varphi_{11}-\varphi_{12}\big]+O(U^3),
\end{equation} where \(\varphi_{11}=\partial^2\varphi/\partial n_a^2\) at fixed
\(n_b\) (not along the equal-density line) and
\(\varphi_{12}=\partial^2\varphi/(\partial n_a\partial n_b)\), both
evaluated at \(n_a=n_b=n\). Inverting Eq.~\eqref{eq:adjoint-inverse} gives
\begin{equation}\label{eq:adjoint-slope}
\frac{\chi_{\rm adj}}{\chi_{\rm adj,free}}=1+Ua_0+U^2\big[(N-1)s_\chi+c_\chi\big]+O(U^3),\qquad s_\chi=-a_0\varphi_{11},
\end{equation} with \(c_\chi\) independent of \(N\). Numerically \(s_\chi\) is
evaluated as a static, \(q\to0\) sum by direct imaginary-time
quadrature; no Matsubara-frequency projection enters. The identity \(s_\chi=-a_0\varphi_{11}\) in Eq.~\eqref{eq:adjoint-slope} was checked against five-point finite
differences of \(\varphi\) to relative \(2\times10^{-10}\) (same
propagators and quadrature). Numerically \(s_\chi<0\) across the
benchmark grid of Sec.~4: at fixed \(n_\sigma\), larger \(N\) lowers
\(\chi_{\rm adj}/\chi_{\rm adj,free}\). Section 5 splits \(s_\chi\) at
\(T\to0\) into exchange and quasiparticle-mass parts.

\subsection{Joint structure}\label{joint-structure}

The two N-coefficients have a common origin and opposite signs across
the benchmark grid of Sec.~4. Both count the other flavors: the \(N-2\) third
flavors \(\rho\notin\{\sigma,\tau\}\) for the pair correlator and the
\(N-1\) flavors \(b\neq a\) on the Hessian diagonal for the adjoint
response; both come from ring diagrams of the free energy at fixed
flavor densities (\(S_3\) from the three-bubble ring of \(F\),
\(s_\chi\) from the density curvature of the two-bubble term
\(\varphi\)). A larger \(N\) at fixed \(n_\sigma\) raises the on-site
pair correlator (\(S_3>0\)) and, on the benchmark grid, lowers the
normalized adjoint response (\(s_\chi<0\)); Sec.~5 shows that the latter is
the difference of two comparable parts of opposite sign. An
approximation with the full structure listed in Sec.~6.4 (fixed free bubble,
constant vertex, RPA response, local sum rule) fixes its uniform vertex
from the local pair correlator and so links the two coefficients; for
that structure the ratio \(\kappa\) in Eq.~\eqref{eq:kappa}, built from exact
quantities only, tells whether both coefficients can be matched. Methods with a different structure
must rederive their own compatibility condition.

\textbf{Size at one point.} At \(n_\sigma=1/6\), \(T=0.5\), going from
SU(2) to SU(6) at fixed \(n_\sigma\) changes \(D\) by
\(4U^2S_3\approx2.7\times10^{-3}U^2\) (compare
\(n_\sigma^2\approx2.8\times10^{-2}\) and
\(US_2\approx7.5\times10^{-3}U\)) and
\(\chi_{\rm adj}/\chi_{\rm adj,free}\) by
\(4U^2s_\chi\approx-1.9\times10^{-2}U^2\). Standard SU(N) TPSC gives the
same value for both systems (Sec.~6). These are asymptotic \(U\to0\) Taylor coefficients.

\section{Benchmark table}\label{benchmark-table}

\begin{figure}
\centering
\includegraphics[width=1\linewidth,height=\textheight,keepaspectratio]{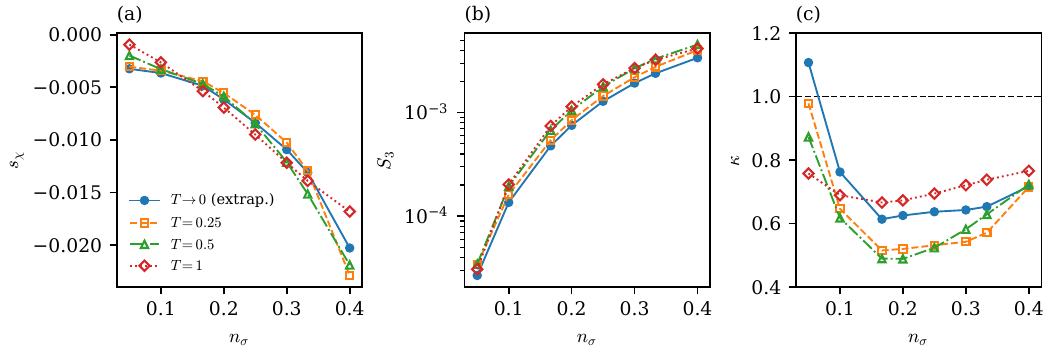}
\caption{N-coefficients on the square lattice (\(t=1\)) at fixed common
\(n_\sigma\), for \(T\to0\) (extrapolated; filled symbols) and
\(T=0.25\), 0.5 and 1 (open symbols). Lines are guides to the eye. (a)
\(s_\chi\), the coefficient of \(U^2(N-1)\) in
\(\chi_{\rm adj}/\chi_{\rm adj,free}\). (b) \(S_3\), the coefficient of
\(U^2(N-2)\) in \(D\), on a logarithmic scale. (c)
\(\kappa=s_\chi/(-a_0S_3/S_2)\) (Sec.~6); the dashed line marks
\(\kappa=1\), the value required for the standard TPSC structure with
the exact \(D\) to reproduce \(s_\chi\). The points are from the full
grid at stored numerical precision. Standard SU(N) TPSC gives
\(s_\chi=S_3=0\).}\label{fig:grid}
\end{figure}

Table~\ref{tab:weak} shows the benchmarks for the square lattice
(\(t=1\)) at fixed \(n_\sigma\). We sample eight fillings,
\(0.05,\,0.10,\,1/6,\,0.20,\,0.25,\,0.30,\,1/3,\,0.40\), at
\(T=0.25,\,0.5,\,1\) and extrapolate to \(T\to0\). Appendix B gives the
convergence checks and extrapolation procedure. Entries are the
N-coefficients \(s_\chi\) (coefficient of \(U^2(N-1)\) in
\(\chi_{\rm adj}/\chi_{\rm adj,free}\)) and \(S_3\) (coefficient of
\(U^2(N-2)\) in \(D\)). The direct finite-\(T\) entries are given
to four significant figures. Appendix B describes their numerical
convergence and the fit-form spread of the \(T\to0\) entries. Figure~\ref{fig:grid} shows all entries
of the grid as functions of \(n_\sigma\).

\begin{table}[!htbp]
\centering
\caption{Exact weak-coupling \(N\)-coefficients at fixed density per flavor.}\label{tab:weak}
\begin{tabular}{@{}
  >{\raggedright\arraybackslash}p{(\linewidth - 8\tabcolsep) * \real{0.2000}}
  >{\raggedright\arraybackslash}p{(\linewidth - 8\tabcolsep) * \real{0.2000}}
  >{\raggedright\arraybackslash}p{(\linewidth - 8\tabcolsep) * \real{0.2000}}
  >{\raggedright\arraybackslash}p{(\linewidth - 8\tabcolsep) * \real{0.2000}}
  >{\raggedright\arraybackslash}p{(\linewidth - 8\tabcolsep) * \real{0.2000}}@{}}
\toprule\noalign{}
\begin{minipage}[b]{\linewidth}\raggedright
\(n_\sigma\)
\end{minipage} & \begin{minipage}[b]{\linewidth}\raggedright
\(s_\chi\), \(T\to0\)
\end{minipage} & \begin{minipage}[b]{\linewidth}\raggedright
\(s_\chi\), \(T=0.5\)
\end{minipage} & \begin{minipage}[b]{\linewidth}\raggedright
\(S_3\), \(T\to0\)
\end{minipage} & \begin{minipage}[b]{\linewidth}\raggedright
\(S_3\), \(T=0.5\)
\end{minipage} \\
\midrule\noalign{}
0.05 & \(-3.2\times10^{-3}\) & \(-1.981\times10^{-3}\) &
\(2.7\times10^{-5}\) & \(3.457\times10^{-5}\) \\
0.10 & \(-3.6\times10^{-3}\) & \(-3.271\times10^{-3}\) &
\(1.4\times10^{-4}\) & \(1.944\times10^{-4}\) \\
1/6 & \(-4.9\times10^{-3}\) & \(-4.687\times10^{-3}\) &
\(4.8\times10^{-4}\) & \(6.771\times10^{-4}\) \\
0.20 & \(-6.2\times10^{-3}\) & \(-5.873\times10^{-3}\) &
\(7.5\times10^{-4}\) & \(1.054\times10^{-3}\) \\
0.25 & \(-8.4\times10^{-3}\) & \(-8.460\times10^{-3}\) &
\(1.3\times10^{-3}\) & \(1.785\times10^{-3}\) \\
0.30 & \(-1.1\times10^{-2}\) & \(-1.212\times10^{-2}\) &
\(1.9\times10^{-3}\) & \(2.676\times10^{-3}\) \\
1/3 & \(-1.3\times10^{-2}\) & \(-1.516\times10^{-2}\) &
\(2.4\times10^{-3}\) & \(3.319\times10^{-3}\) \\
0.40 & \(-2.0\times10^{-2}\) & \(-2.191\times10^{-2}\) &
\(3.4\times10^{-3}\) & \(4.541\times10^{-3}\) \\
\bottomrule
\end{tabular}
\end{table}

Notes on the table:

\begin{itemize}
\tightlist
\item
  \(n_\sigma=1/6,\,1/4,\,1/3\) correspond to one particle per site for
  SU(6), SU(4), SU(3).
\item
  The full grid (\(T=0.25\) and \(T=1\) as well) is plotted in Fig. 1.
  The data archive includes the full-precision benchmark CSV, with numerical-error
  estimates for \(s_\chi\) and \(S_3\) and fit-form spreads for the
  extrapolated entries. A NumPy script recomputes the finite-temperature
  entries. Signs are the same on the whole grid: \(s_\chi<0\),
  \(S_3>0\). Both grow in magnitude with \(n_\sigma\) at \(T\to0\).
\item
  Extrapolation, convergence checks and an independent check of the
  counting are described in Appendix B.
\end{itemize}

\section{\texorpdfstring{Exchange and mass parts of \(s_\chi\) at
\(T\to0\)}{Exchange and mass parts of s\_\textbackslash chi at T\textbackslash to0}}\label{exchange-and-mass-parts-of-s_chi-at-tto0}

At \(T\to0\) we write the uniform static adjoint response of the normal
state in the Landau form \(\chi_{\rm adj}=\nu^*/(1+F_0^a)\), with
\(\nu^*\) the per-flavor quasiparticle density of states and \(F_0^a\)
the adjoint-channel Landau parameter, taken in the \(\omega\)-limit. The
square-lattice Fermi surface is not rotationally symmetric, and in
general the response follows from an integral equation along the Fermi
surface. At \(O(U^2)\) the scalar form is sufficient: the \(O(U)\)
adjoint Landau function \(f_{\sigma\sigma}-f_{\sigma\ne\tau}\) is the
constant \(-U\), so its anisotropic second-order part enters only
through one double Fermi-surface average, while Fermi-surface
deformation and residue corrections enter only through \(\nu^*\) and
meet the anisotropic part only at \(O(U^3)\). Here \(F_0^a\) therefore
means \(\nu_0\) times the double average, defined below, of the adjoint
Landau function; we do not claim that a single \(\ell=0\) parameter
describes the response beyond \(O(U^2)\). Fermi-surface averages use the
free Fermi surface with the measure
\begin{equation}\label{eq:fermi-surface-measure}
d\mu_k\equiv\delta(\xi_k)\,\frac{d^2k}{(2\pi)^2}=\frac{d\ell_k}{(2\pi)^2\,|v_F(k)|},\qquad \int d\mu_k=\nu_0,\qquad
\langle X\rangle_{\rm FS}\equiv\nu_0^{-2}\!\int\! d\mu_k\,d\mu_{k'}\,X(k,k'),
\end{equation} with \(d\ell_k\) the line element along the free Fermi surface
(\(\xi_k=0\), with the dispersion in Eq.~\eqref{eq:hamiltonian}) and \(v_F(k)=\nabla_k\varepsilon_k\) evaluated on that
surface. At \(O(U^2)\) and fixed \(n_\sigma\), the \((N-1)U^2\) parts of
the two factors give
\begin{equation}\label{eq:mass-exchange}
s_\chi(T\to0)=\frac{A-\mathcal B}{\nu_0},
\end{equation} where:

\begin{itemize}
\tightlist
\item
  \(A\) is the coefficient of \((N-1)U^2\) in \(\nu^*\), the \emph{mass}
  (quasiparticle density-of-states) part. It includes the Fermi-surface
  deformation at fixed density, the second-order chemical-potential
  shift and the frequency renormalization. Equivalently, with the
  per-flavor specific-heat coefficient
  \(\gamma\equiv\lim_{T\to0}C_V/(NT)\), where \(C_V\) is the specific
  heat per site, so that \(\gamma=(\pi^2/3)\nu^*\) and
  \(\gamma_{\rm free}=(\pi^2/3)\nu_0\), \(A/\nu_0\) is the coefficient
  of \((N-1)U^2\) in the dimensionless ratio
  \(\gamma/\gamma_{\rm free}\) at fixed \(n_\sigma\).
\item
  \(\mathcal B\) is the \emph{exchange} part. The second-order
  same-flavor Landau function is
  \(f_{\sigma\sigma}(k,k')=(N-1)U^2\Pi(k-k')\), with
  \(\Pi(\mathbf q)\equiv\lim_{T\to0}\chi_0(\mathbf q,0)\ge0\) the static
  particle--hole bubble in the per-flavor convention of Eq.~\eqref{eq:free-bubble}, and
\begin{equation}\label{eq:exchange}
  \mathcal B\equiv\int d\mu_k\,d\mu_{k'}\,\Pi(k-k')=\nu_0^2\langle\Pi\rangle_{\rm FS},
  \end{equation} so that the \((N-1)U^2\) coefficient of \(F_0^a\) is
  \(\mathcal B/\nu_0\).
\end{itemize}

Both \(A\) and \(A-\mathcal B=\nu_0s_\chi(T\to0)\) are fixed by
fixed-density observables: the specific-heat coefficient and the
cross-\(N\) slope of \(\chi_{\rm adj}\). The split therefore does not
depend on how the chemical potential and the Hartree shift are booked.
This reading is the N-resolved form of the general lattice reading of
the interaction factor from \(\chi/\gamma\) {[}13, 14{]}, not a separate
method. A static (\(q\)-limit) diagrammatic split of the same total
moves the quasiparticle-residue term from the exchange part to the
self-energy part; the two splits are related by a closed-form
rearrangement, and they agree numerically, which we use only as a
consistency check.

We evaluated the \(T\to0\) split on nine fillings,
\(0.05,\,0.10,\,0.15,\,0.20,\,0.25,\,0.30,\,1/3,\,0.35,\,0.40\).
This grid samples the zero-temperature decomposition. Table~\ref{tab:weak}
uses a separate grid for the coefficient benchmarks across temperatures.
A second, independent diagrammatic implementation (four fillings
between 0.125 and 1/3) and a third route that uses only the second-order
free energy at fixed density (its \(T^2\) coefficient for \(A\), the
cross-\(N\) slope of \(\chi_{\rm adj}\) for \(A-\mathcal B\); two
fillings) agree with it, with exchange shares \(s\) (defined below)
differing by at most 0.003 and the second implementation also matching
the other routes in \(A\) and \(\mathcal B\); a finer-grid recomputation
at \(n_\sigma=1/3\) gives \(s=0.638\).

\begin{itemize}
\tightlist
\item
  \textbf{Signs.} On the whole grid the mass part raises
  \(\chi_{\rm adj}\) (\(A>0\)) and the exchange part lowers it
  (\(\mathcal B>0\)).
\item
  \textbf{Relative size.} At every sampled filling the two parts are of
  comparable size, with the exchange part the larger:
  \(\mathcal B/A\approx1.6\)--\(1.8\), and the exchange share
  \(s\equiv\mathcal B/(A+\mathcal B)\) is \(s\approx0.62\)--\(0.65\).
\item
  \textbf{Filling dependence.} The share is lowest near
  \(n_\sigma\approx0.15\) and rises at low density towards \(2/3\), the
  formal dilute limit in two dimensions.
\end{itemize}

The quoted ranges apply to the nine sampled fillings, with empirical
convergence uncertainties (Appendix B).

This extends the second-order decomposition of the continuum SU(N) Fermi
liquid {[}1{]} (exchange suppresses the flavor response, the mass
enhances it, and the exchange part is the larger) to the square lattice
at \(O(U^2)\) and fixed \(n_\sigma\). The continuum and lattice ratios
are separate results; neither is used to infer the other. The form of
the split has lattice precedents. In DMFT for the Hubbard model the
uniform spin response has been written as the quasiparticle density of
states times an interaction factor equivalent to the Wilson ratio
\(\chi/\gamma\) {[}13, Eq. (29){]}, and Krien et al.~derived the
relation between the static susceptibility, the quasiparticle density of
states and the Landau parameter {[}14, Eqs. (30)--(33){]}; neither is a
bare \(O(U^2)\) calculation. On the square lattice the second-order
\(F_0^a\) was computed with effective-mass corrections neglected
{[}15{]}, and slave-boson calculations for the three-dimensional
extended Hubbard model give both the quasiparticle mass and \(F_0^a\)
{[}16{]}. For the orbitally degenerate Anderson impurity, Yoshimori
related the impurity spin and orbital susceptibilities to a
specific-heat enhancement and zero-frequency vertex terms {[}17,
pp.~75--76, Eqs. (4·9), (4·12)--(4·13){]}. At \(J=0\) one of the two
vertex terms vanishes. These relations give an impurity precedent for
the split. Ref. {[}17{]} does not tabulate the bare second-order
N-coefficients discussed here. The lattice works {[}13--16{]} treat
SU(2); what is specific here is the square lattice, the complete bare
\(O(U^2)\) order, fixed \(n_\sigma\), N-explicit coefficients of the two
parts and their quantitative comparison across fillings.

As a further check, the \(\omega\)-limit Fermi-surface average of the
second-order \emph{inter}-flavor Landau function (a particle--hole
bubble at \(k-k'\) and a Cooper bubble at \(k+k'\), whose logarithm is
integrable) was computed directly. At all nine fillings it
agrees with its static counterpart from the second-order free energy, a
relation that holds only as \(T\to0\) and is therefore not an algebraic
identity. With the split above this also gives the full \(T\to0\)
coefficient \((N-1)s_\chi+c_\chi\) on these fillings.

\section{\texorpdfstring{Application I: standard SU(N) TPSC and the
\(\kappa\)
constraint}{Application I: standard SU(N) TPSC and the \textbackslash kappa constraint}}\label{application-i-standard-sun-tpsc-and-the-kappa-constraint}

\subsection{Context}\label{context}

The TPSC approach {[}18{]} describes the normal state of Hubbard-type
models with a constant spin vertex \(U_{\rm sp}\) fixed by a local sum
rule and an ansatz for the on-site pair correlator; its SU(N)
generalization {[}19, Sec.~11.4 and App. A.2{]} depends only on the filling
per flavor {[}19, p.~241{]}. Profe et al.~{[}21, Sec.~3.1, Eqs. (57)--(58){]}
show the analogous single-orbital reduction for their density--density
multi-orbital model with equal interaction strengths and no
inter-orbital hopping. The corresponding independence at fixed
per-flavor density follows from Ref.~{[}19{]} with the conventions in
Sec.~\ref{standard-sun-tpsc-to-ou2}. Its consequence is documented in {[}19{]}: compared with
DQMC data from {[}22{]}, SU(N) TPSC underestimates \(D\) and
overestimates \(U_{\rm sp}\) for \(N\ge3\) {[}19, pp.~242--243, Figs.
11.12--11.13{]}. The weak-coupling coefficients of Secs.~3--4 quantify this
deficiency as \(U\to0\) and have the same sign (Secs.~6.3 and 6.4).

Ref. {[}20{]} reports a generalization of TPSC to SU(N) and gives
examples for response functions. Only the conference abstract {[}20{]} is
available, and it does not specify the pair-correlator ansatz or report
a benchmark of the coefficients in Secs.~3--4. To our knowledge, neither the
coefficients of Secs.~3--4 nor a constraint of the kind derived in Sec.~6.4 has
been reported.

\subsection{\texorpdfstring{Standard SU(N) TPSC to
\(O(U^2)\)}{Standard SU(N) TPSC to O(U\^{}2)}}\label{standard-sun-tpsc-to-ou2}

We follow Ref.~{[}19, Eqs. (11.18)--(11.22) and (A.26)--(A.31){]}
with the following conventions. We use \(\chi_0\) per flavor. The
reference's full free bubble is \(N\chi_0\) when the frequency-summed
fraction in Eqs. (11.20) and (A.19) is used with \(1/N_k\) in place of
\(T/N_k\). Appendix A gives the flavor-response normalization.
In Eqs. (A.30) and (A.31) we read the already reduced response as
\(\chi_{\rm sp}/[N(N-1)]=\chi_{\rm adj}\).
In this convention the adjoint channel closes. For a constant irreducible
vertex \(\Gamma_{\sigma\upsilon}=\Gamma_d\delta+\Gamma_o(1-\delta)\),
the third-flavor term \((N-2)\Gamma_o\chi_o\) cancels in
\(\chi_d-\chi_o\), so
\begin{equation}\label{eq:tpsc-response}
\chi^{\rm TPSC}_{\rm adj}(Q)=\frac{\chi_0(Q)}{1-U_{\rm sp}\chi_0(Q)} .
\end{equation} The local equal-time sum rule and the ansatz read
\begin{equation}\label{eq:tpsc-sum-rule}
\sum_Q\frac{\chi_0(Q)}{1-U_{\rm sp}\chi_0(Q)}=n-D,\qquad D=\frac{U_{\rm sp}}U\,n^2 .
\end{equation} These involve only \(n\), \(T\) (through \(\chi_0\)) and \(U\), so on
the standard solution branch \(U_{\rm sp}\), \(D\) and
\(\chi_{\rm adj}/\chi_{\rm adj,free}\) have no N-dependence at any
order.

Expanding
\(S_1+U_{\rm sp}S_2+U_{\rm sp}^2S_3+\dots=n-(U_{\rm sp}/U)n^2\) order by
order:
\begin{subequations}\label{eq:tpsc-expansions}
\begin{align}
U_{\rm sp}&=U-\frac{U^2S_2}{n^2}+U^3\!\left(\frac{S_2^2}{n^4}-\frac{S_3}{n^2}\right)+O(U^4),
\label{eq:tpsc-vertex-expansion}\\
D^{\rm TPSC}&=n^2-US_2+U^2\!\left(\frac{S_2^2}{n^2}-S_3\right)+O(U^3),
\label{eq:tpsc-D-expansion}\\
\frac{\chi^{\rm TPSC}_{\rm adj}}{\chi_{\rm adj,free}}&=1+Ua_0+U^2\!\left(a_0^2-\frac{a_0S_2}{n^2}\right)+O(U^3).
\label{eq:tpsc-response-expansion}
\end{align}
\end{subequations} Both \(O(U^2)\) N-coefficients are zero.

\subsection{Comparison with the exact
coefficients}\label{comparison-with-the-exact-coefficients}

Table~\ref{tab:exact-tpsc} compares the exact expansions in
Eqs.~\eqref{eq:weak-expansions} with the TPSC expansions in
Eqs.~\eqref{eq:tpsc-expansions}.

\begin{table}[!htbp]
\centering
\caption{Weak-coupling coefficients of exact and standard TPSC responses.}\label{tab:exact-tpsc}
\begin{tabular}{@{}
  >{\raggedright\arraybackslash}p{(\linewidth - 6\tabcolsep) * \real{0.2500}}
  >{\raggedright\arraybackslash}p{(\linewidth - 6\tabcolsep) * \real{0.2500}}
  >{\raggedright\arraybackslash}p{(\linewidth - 6\tabcolsep) * \real{0.2500}}
  >{\raggedright\arraybackslash}p{(\linewidth - 6\tabcolsep) * \real{0.2500}}@{}}
\toprule\noalign{}
\begin{minipage}[b]{\linewidth}\raggedright
\end{minipage} & \begin{minipage}[b]{\linewidth}\raggedright
\(O(U)\)
\end{minipage} & \begin{minipage}[b]{\linewidth}\raggedright
\(O(U^2)\), TPSC
\end{minipage} & \begin{minipage}[b]{\linewidth}\raggedright
\(O(U^2)\), exact
\end{minipage} \\
\midrule\noalign{}
\(\chi_{\rm adj}/\chi_{\rm adj,free}-1\) & \(a_0\) &
\(a_0^2-a_0S_2/n^2\) & \((N-1)s_\chi+c_\chi\) \\
\(D-n^2\) & \(-S_2\) & \(S_2^2/n^2-S_3\) & \((N-2)S_3+D_2\) \\
N-coefficient & --- & \(0,\;0\) & \(s_\chi<0,\;S_3>0\) \\
\bottomrule
\end{tabular}
\end{table}

TPSC reproduces both \(O(U)\) coefficients. At \(O(U^2)\) its
N-coefficients are zero, while the exact ones are nonzero. The
comparison isolates the coefficients of \(N\).

\subsection{\texorpdfstring{Constraint on N-dependent ansätze:
\(\kappa\)}{Constraint on N-dependent ansätze: \textbackslash kappa}}\label{constraint-on-n-dependent-ansuxe4tze-kappa}

Any ansatz intended to be exact through \(O(U^2)\) at fixed \(n_\sigma\)
must (i) leave the \(O(U)\) coefficients unchanged, since TPSC already
reproduces them, and (ii) reproduce both N-coefficients: \[
\partial_N D=U^2S_3+O(U^3),\qquad \partial_N\frac{\chi_{\rm adj}}{\chi_{\rm adj,free}}=U^2s_\chi+O(U^3).
\]

Now keep the standard TPSC structure (fixed free bubble \(\chi_0\),
constant vertex \(U_{\rm sp}\), RPA form in Eq.~\eqref{eq:tpsc-response}, and the sum rule in
Eq.~\eqref{eq:tpsc-sum-rule})
and change only the ansatz for \(D\). The most favorable choice is the
exact \(D\) of Sec.~3.2. Substituting it into the sum rule gives \[
U_{\rm sp}=U-U^2\,\frac{(N-1)S_3+D_2}{S_2}+O(U^3),
\] so \(\partial_NU_{\rm sp}=-U^2S_3/S_2\) and the implied N-coefficient
of \(\chi_{\rm adj}/\chi_{\rm adj,free}\) is \(-a_0S_3/S_2\). Matching
the exact \(s_\chi\) requires
\begin{equation}\label{eq:kappa}
\kappa\equiv\frac{s_\chi}{-a_0S_3/S_2}=1 .
\end{equation}
On the sampled grid [Fig.~\ref{fig:grid}(c)] \(\kappa\) ranges over 0.49--1.11:
0.49--0.77 for \(n_\sigma\ge0.1\), and 0.76--1.11 at \(n_\sigma=0.05\).
For \(n_\sigma\ge0.1\) this structure would overestimate the magnitude
of the negative N-slope of \(\chi_{\rm adj}/\chi_{\rm adj,free}\) by a
factor \(1/\kappa\approx1.3\)--2. Feeding a known \(D\) into the sum
rule to fix \(U_{\rm sp}\) is also the procedure of {[}19, Fig. 11.13{]},
there with DQMC values of \(D\); \(\kappa\) states what such a
\(U_{\rm sp}\) implies for \(\chi_{\rm adj}\) as \(U\to0\). Finite-\(T\)
points alone already give \(\kappa\ne1\), so the conclusion does not
rely on the \(T\to0\) extrapolation. Section 8 tests the same
construction at finite \(U\).

The identity \(s_\chi=-a_0\varphi_{11}\) gives
\(\kappa=\varphi_{11}S_2/S_3\). This ratio compares the density
curvature of the second-order pair free energy with the bubble-moment
ratio forced by the local sum rule. At \(n_\sigma=0.05\), the finite-\(T\)
values reach \(0.98\) at \(T=0.25\), and the \(T\to0\) estimate is \(1.11\).

For the half-filled SU(2) model at finite coupling, Martin et al. found
that using DiagMC double occupancy in TPSC reduces but leaves a
discrepancy in the spin correlation length {[}23, Fig.~16{]}.
TPSC+ and TPSC+SFM modify the particle-hole bubble itself
{[}24, Eqs.~(36)--(39){]}. Equation~\eqref{eq:kappa} gives a
compatibility test for the fixed free bubble, constant vertex, RPA
response and local sum rule specified above. A method that modifies
one of those ingredients has its own compatibility condition.

\section{Application II: single-site
DMFT}\label{application-ii-single-site-dmft}

Single-site dynamical mean-field theory (DMFT) keeps a local self-energy
and a local irreducible vertex. The bare second-order local self-energy
carries the factor \(N-1\) in the degenerate models of Refs. {[}5,
6{]}. The same degeneracy factor appears in the low-temperature local
self-energy of Ref. {[}7{]}, expressed there using the renormalized
vertex. We expanded single-site DMFT for the model of Sec.~2 to \(O(U^2)\)
at fixed \(n_\sigma\), on the grid of Sec.~4. As \(U\to0\) the impurity
problem is built from the free local Green function, so each bubble in
the counting of Sec.~3.2 is replaced by the local bubble \[
\chi_L(i\omega_\ell)\equiv\frac1{N_k}\sum_{\mathbf q}\chi_0(\mathbf q,i\omega_\ell)=\chi_0(r=0,i\omega_\ell),\qquad S^L_p\equiv T\sum_\ell\chi_L(i\omega_\ell)^p .
\] For each quantity, two definitions have to be kept apart.

\textbf{Pair correlator.} For the standard (impurity/thermodynamic)
\(D\) of DMFT, the counting of Sec.~3.2 gives an \(O(U)\) coefficient
\(-S_2^L\) and an N-coefficient \[
S_3^L=T\sum_\ell\chi_L(i\omega_\ell)^3 .
\] Because \(\chi_0\ge0\), Jensen's inequality gives \(S_3^L\le S_3\);
the difference
\(S_3-S_3^L=T\sum_\ell\big[\langle\chi_0^3\rangle_{\mathbf q}-\langle\chi_0\rangle_{\mathbf q}^3\big]\)
comes entirely from the momentum dependence of the bubble. On all 32
cells of the grid, \(0<S_3^L\le S_3\), with ratio
\(S_3^L/S_3=0.60\)--\(0.996\); at \(T\to0\) the ratio is about
0.61--0.89, with a spread between extrapolation forms of up to 0.0033.
The gap is larger overall at low density and low temperature, but not
monotonically: at \(n_\sigma=0.05\) the ratio is 0.596 at \(T=0.25\) and
0.614 at \(T\to0\). Already at \(O(U)\), \(S_2^L/S_2=0.86\)--\(0.99\),
so for repulsive \(U\) the DMFT impurity \(D\) is \emph{larger} than the
exact one by \(U(S_2-S_2^L)\); what is too small is the linear
coefficient of \(|D-n^2|\).

If instead \(D\) is obtained from the DMFT lattice two-particle response
\(\chi_{ab}\), or from the charge-channel sum rule, the resulting
\emph{two-particle D estimator} has N-coefficient exactly \(S_3\). These
are estimators, not the standard \(D\). In DMFT the N-coefficient of
\(D\) therefore depends on which definition is used: \(S_3^L\) for the
standard \(D\), \(S_3\) for the two-particle estimator.

\textbf{Adjoint susceptibility.} We use the uniform static response
defined by the lattice Bethe--Salpeter equation with the full local
vertex, which for this response is equivalent to the free-energy Hessian
route of Sec.~3.3 with the \(O(U^2)\) interaction term evaluated with local
propagators. The free uniform normalization remains
\(a_0=\chi_0(\mathbf q\to0,0)\). It reproduces the \(O(U)\) coefficient
\(a_0\). Its N-coefficient \(s_\chi^{\rm D}\) equals the on-site
(\(r=0\)) term of the real-space form of \(s_\chi\) (Sec.~3.3): the DMFT
diagrams have the same topology as the exact ones and keep only the
on-site spatial configuration. On all 32 cells \(s_\chi^{\rm D}\) has
the same sign as \(s_\chi\), with ratio
\(s_\chi^{\rm D}/s_\chi=0.36\)--\(0.99\). As for \(D\), the gap is
larger overall at low density and low temperature but not monotonic (at
\(T\to0\) the ratio is 0.735 at \(n_\sigma=1/6\) and 0.726 at 0.20). At
the 24 finite-\(T\) cells the gap \(s_\chi-s_\chi^{\rm D}\) is dominated
by the non-local self-energy (its contribution divided by the gap is
0.87--2.01). This ratio is signed and can exceed one because the
non-local vertex partially cancels the self-energy contribution in
18 cells. The vertex reinforces it in the other six.

Table~\ref{tab:dmft} lists representative ratios.

\begin{table}[!htbp]
\centering
\caption{Ratios of single-site DMFT to lattice \(N\)-coefficients.}\label{tab:dmft}
\begin{tabular}{@{}
  >{\raggedright\arraybackslash}p{(\linewidth - 8\tabcolsep) * \real{0.2000}}
  >{\raggedright\arraybackslash}p{(\linewidth - 8\tabcolsep) * \real{0.2000}}
  >{\raggedright\arraybackslash}p{(\linewidth - 8\tabcolsep) * \real{0.2000}}
  >{\raggedright\arraybackslash}p{(\linewidth - 8\tabcolsep) * \real{0.2000}}
  >{\raggedright\arraybackslash}p{(\linewidth - 8\tabcolsep) * \real{0.2000}}@{}}
\toprule\noalign{}
\begin{minipage}[b]{\linewidth}\raggedright
\(n_\sigma\)
\end{minipage} & \begin{minipage}[b]{\linewidth}\raggedright
\(S_3^L/S_3\), \(T\to0\)
\end{minipage} & \begin{minipage}[b]{\linewidth}\raggedright
\(S_3^L/S_3\), \(T=0.25\)
\end{minipage} & \begin{minipage}[b]{\linewidth}\raggedright
\(s_\chi^{\rm D}/s_\chi\), \(T\to0\)
\end{minipage} & \begin{minipage}[b]{\linewidth}\raggedright
\(s_\chi^{\rm D}/s_\chi\), \(T=0.25\)
\end{minipage} \\
\midrule\noalign{}
0.05 & 0.61 & 0.60 & 0.36 & 0.45 \\
0.10 & 0.82 & 0.81 & 0.58 & 0.65 \\
1/6 & 0.89 & 0.91 & 0.73 & 0.79 \\
0.20 & 0.89 & 0.91 & 0.73 & 0.78 \\
0.25 & 0.88 & 0.92 & 0.73 & 0.78 \\
0.30 & 0.89 & 0.92 & 0.77 & 0.83 \\
1/3 & 0.88 & 0.92 & 0.80 & 0.87 \\
0.40 & 0.87 & 0.90 & 0.83 & 0.90 \\
\bottomrule
\end{tabular}
\end{table}

Ratios of the single-site DMFT N-coefficients to the exact ones
(standard \(D\); uniform static \(\chi_{\rm adj}\)), rounded to two
decimals. All entries are positive (same sign). \(T\to0\) ratios are
formed from extrapolated values; the spread between extrapolation forms
is up to 0.0033 for the \(D\) ratio (at \(n_\sigma=0.05\)) and 0.0017
for the \(\chi\) ratio (at \(n_\sigma=0.40\)). Figure 2 shows all four
temperatures.

\begin{figure}
\centering
\includegraphics[width=0.75\linewidth,height=\textheight,keepaspectratio]{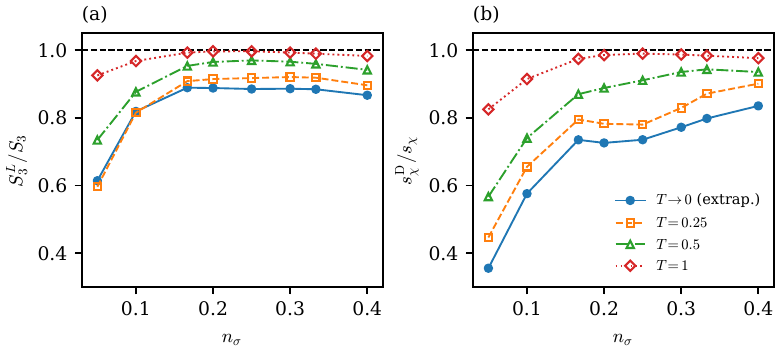}
\caption{Ratios of single-site DMFT N-coefficients to the exact ones on
the square lattice (\(t=1\)) at fixed common \(n_\sigma\), for \(T\to0\)
(extrapolated; filled symbols) and \(T=0.25\), 0.5 and 1 (open symbols);
lines are guides to the eye. (a) Standard (impurity/thermodynamic)
\(D\): \(S_3^L/S_3\). The two-particle D estimator has ratio 1 (not
shown). (b) Uniform static \(\chi_{\rm adj}\):
\(s_\chi^{\rm D}/s_\chi\). Both ratios are positive and below 1 on the
whole grid. The dashed horizontal lines mark a ratio of one. \(U\to0\)
coefficients only.}\label{fig:dmft}
\end{figure}

In summary, single-site DMFT gives both N-coefficients with the correct
sign and captures their on-site parts; the remainder is non-local, and
its standard \(D\) and two-particle D estimator differ in their
N-coefficient. Numerical checks for this \(U\to0\) single-site DMFT
expansion are summarized in Appendix C.

\section{\texorpdfstring{Application III: paired finite-\(U\) comparison
with
DQMC}{Application III: paired finite-U comparison with DQMC}}\label{application-iii-paired-finite-u-comparison-with-dqmc}

We benchmark TPSC supplied with a DQMC estimate of \(D\) on periodic
\(8\times8\) and \(12\times12\) square lattices at \(U/t=3\),
\(T/t=0.25\), and \(N=2,3\). There are two time steps,
\(t\Delta\tau=0.10\) and \(0.05\). The measured per-flavor densities
are close to \(1/3\) and differ by at most \(1.7\times10^{-4}\)
between the two \(N\) values. For each sector we use
\(R=\chi_{\rm adj}/\chi_{\rm adj,free}\), with the free response on the
same lattice at that sector's measured density. We supply the measured
\(D\) to the TPSC sum rule, following Ref.~{[}19,~Fig.~11.13{]} in the
conventions of Sec.~\ref{standard-sun-tpsc-to-ou2}. With
\(\Delta X\equiv X(N=3)-X(N=2)\), define
\begin{equation}\label{eq:finite-residual}
\Delta R_{\rm resid}\equiv
\Delta R_{\rm TPSC,\,DQMC\text{-}D}-\Delta R_{\rm DQMC}.
\end{equation}

\begin{table}[!htbp]
\centering
\caption{Paired \(N=2\to3\) comparison on two periodic square lattices
at \(U/t=3\), \(T/t=0.25\), and target \(n_\sigma=1/3\).
\(\Delta n_\sigma\) is the measured per-flavor density difference.
Parentheses give one estimated jackknife SE. The TPSC column uses
the DQMC pair correlator as input. The residual SE follows from a joint
jackknife of the TPSC and DQMC estimates (Appendix C).}
\label{tab:finite}
\begin{tabular}{@{}rrrrrr@{}}
\toprule
\(L\) & \(t\Delta\tau\) & \(10^4\Delta n_\sigma\) &
\(\Delta R_{\rm DQMC}\) & \(\Delta R_{\rm TPSC,\,DQMC\text{-}D}\) &
\(\Delta R_{\rm resid}\) \\
\midrule
8  & 0.10 & \(-1.41\) & \(+0.024(11)\) & \(-0.05280(12)\) & \(-0.077(11)\) \\
8  & 0.05 & \(-1.18\) & \(+0.048(10)\) & \(-0.05317(9)\) & \(-0.101(10)\) \\
12 & 0.10 & \(+1.44\) & \(-0.058(15)\) & \(-0.08734(23)\) & \(-0.029(15)\) \\
12 & 0.05 & \(+1.66\) & \(-0.050(23)\) & \(-0.08811(42)\) & \(-0.038(23)\) \\
\bottomrule
\end{tabular}
\end{table}

For the two time steps, the residual on \(8\times8\) is negative by
7.31 and 10.08 estimated joint jackknife SEs. On \(12\times12\) its
central value is smaller in magnitude, at 1.95 and 1.64 SEs. The
DQMC central values themselves change sign with size at both steps.
The limiting sign and the connection between this finite-\(U\)
difference and the weak-coupling coefficients remain open.

A separate \(8\times8\) batch spans \(U/t=2,3\) and the two target
densities \(0.2\) and \(1/3\) (Table~\ref{tab:broad-batch}, Appendix C).
The broader batch includes a comparison of the standard TPSC pair
correlator with DQMC. At target density \(1/3\), its response residual
has the same negative sign as the \(8\times8\) entries of
Table~\ref{tab:finite}. At target density \(0.2\) the residual is
unresolved.

These comparisons use the measured densities and the two finite time
steps. At each \(N\), the residual \(F_N=R_{\rm TPSC,DQMC\text{-}D}
-R_{\rm DQMC}\) can vary with density. Its leading displacement from
a common target \(n_*\) for a pair of chains is
\(F'_3(n_*)(n_3-n_*)-F'_2(n_*)(n_2-n_*)\), where \(n_2,n_3\) are the
measured densities. The local slopes are unmeasured. Interpolation in
chemical potential would resolve the common-density displacement,
and finer time steps would test convergence to continuous time.
Appendix C gives the simulation and analysis details.

\subsection{Boundary sensitivity at weak coupling}

We recomputed the weak-coupling coefficients on each of the two finite
lattices with a common boundary twist for all flavors. The momenta are
\(k_j=(2\pi m_j+\theta_j)/L\), and the free chemical potential is
retuned at every twist to keep \(n_\sigma=1/3\).
Table~\ref{tab:weak-twist} gives the resulting coefficients at
\(T/t=0.25\). At \(L=8\), a single-axis antiperiodic boundary
condition reverses the sign of \(s_\chi\) and brings \(\kappa\)
close to unity. With antiperiodic boundary conditions along both
axes, the \(L=8\) and \(L=12\) values of \(s_\chi\) nearly coincide.

\begin{table}[!htbp]
\centering
\caption{Weak-coupling coefficients \((t^2s_\chi,\kappa)\) at
\(T/t=0.25\) and fixed average density \(n_\sigma=1/3\). Each
boundary twist \((\theta_x,\theta_y)\) acts on all flavors. The periodic
\(L=128\) benchmark from the Sec.~4 data grid
at the same temperature and density is \((-0.01294,0.571)\).}
\label{tab:weak-twist}
\begin{tabular}{@{}rrrr@{}}
\toprule
\(L\) & \((0,0)\) & \((\pi,0)\) & \((\pi,\pi)\) \\
\midrule
8  & \((+0.00381,-0.228)\) & \((-0.02662,0.967)\) & \((-0.01415,0.631)\) \\
12 & \((-0.01887,0.779)\) & \((-0.00933,0.429)\) & \((-0.01469,0.636)\) \\
\bottomrule
\end{tabular}
\end{table}

For periodic \(L=8\), the mean particle count per flavor is \(64/3\),
near the 21-particle closed shell. The free chemical potential lies
between the 21st and 22nd one-particle levels, which are separated by
\(0.8284t\), about \(3.31T\). The 21st and 22nd ordered levels share a
degenerate shell under each of the two antiperiodic twists in the
table. The fixed-size comparison establishes the sensitivity of the
weak-coupling slope to the discrete momentum grid. Whether boundary
effects account for the reversal of the DQMC central values or for
the size dependence of the \(U/t=3\) residual remains open.

\section{Discussion and Outlook}\label{discussion-and-outlook}

At fixed density per flavor, the two exact coefficients in
Eqs.~\eqref{eq:weak-expansions} give a joint test of approximations to
local double occupancy per flavor pair and to the uniform flavor
response. One can first compare the net coefficients \(S_3,s_\chi\)
with Table~\ref{tab:weak} and then, for a method that also gives the
specific heat, check the mass and exchange parts of \(s_\chi\)
separately using Eqs.~\eqref{eq:mass-exchange} and \eqref{eq:exchange}.
In the per-site, per-flavor convention of Sec.~5, the mass
part \(A\) is \(\nu_0\) times the \((N-1)U^2\) coefficient of
\(\gamma/\gamma_{\rm free}\) and the exchange part is
\(\mathcal B=A-\nu_0s_\chi\). Agreement in the net coefficient can
hide compensating errors. The compatibility condition
\eqref{eq:kappa} makes the joint test explicit for the standard TPSC
response structure. The finite-coupling benchmark in Sec.~8 measures
the difference between the two methods at the measured densities and
time steps. Its connection to the weak-coupling coefficient remains
open.

The square-lattice results describe the homogeneous, SU(N)-symmetric
normal state for \(n_\sigma\le0.40\), below SU(2) half filling.
Comparisons with continuum gases, experiments, and materials are outside
the scope of the results. The exact weak-coupling coefficients are
Taylor coefficients at \(U=0\), with numerical estimates. Their
quantitative range at finite \(U\) remains open. Section 8 compares a
TPSC variant with DQMC at finite \(U\), leaving direct tests of the
weak-coupling expansion at finite coupling open. The convergence checks
in Secs.~4, 5, and 7 give empirical numerical uncertainties. The spread
between \(T\to0\) fit forms measures extrapolation sensitivity. These
estimates give neither rigorous numerical bounds nor strict
extrapolation error bars.

Only part of the next order is known. For \(D\), only the flavor-RPA
chain at \(O(U^3)\), \(-(N^2-3N+3)U^3S_4\), was evaluated. Its ratio to
the \(O(U^2)\) N-dependent term, \(r_3=(N^2-3N+3)US_4/[(N-2)S_3]\), is
\((0.43\)--\(0.54)(U/t)\) at one particle per site for SU(3), SU(4) and
SU(6) over the four temperatures. Across \(N=3\)--6 and the sampled
fillings from 1/6 to 1/3, \(r_3\) is 26--93\% at \(U/t=1\), and the
estimated \(10\%\) cutoff on that grid is \(U/t\approx0.11\).
This estimate covers the ring term only. A bound on the full
remainder would require the other third-order contributions. On the \(2\times2\) cluster the full fitted
\(O(U^3)\) coefficient is about 2.0--2.2 times the chain value, and this
cannot be extrapolated to the lattice. For \(\chi_{\rm adj}\) no
\(O(U^3)\) term was computed. The next order could be tested through its
N-slope directly, for example by comparing ED or perturbative
coefficients at neighboring \(N\) at equal \(n_\sigma\), rather than by
comparing a full \(c_3\) with a partial \(O(U^2)\) N-term.

A systematic comparison of the N-independent \(O(U^2)\) terms
\(D_2\) and \(c_\chi\) across methods remains open.

The TPSC statements of Sec.~6 follow analytically from Ref.~{[}19{]}
with the conventions in Sec.~\ref{standard-sun-tpsc-to-ou2}.
The numerical TPSC comparison is in Sec.~8. An open structural question
is what momentum or frequency dependence of the vertex, with the free
bubble and the sum rule kept, would be sufficient to match both
N-coefficients; the \(\kappa\) condition holds only for the structure of
Sec.~6.4. For other approximate methods that must match a local pair
correlator and a uniform response at the same time, an analogous
compatibility test can be rederived from each method's own structure,
preferably at finite-\(T\) points. The DMFT statements of Sec.~7 concern
single-site DMFT as \(U\to0\); finite-\(U\) DMFT, cluster extensions and
the N-independent DMFT parts are not addressed. Comparisons of the same
kind for further approximate methods are in progress.

At finite \(U\), the DQMC data of {[}22{]} used for comparison in {[}19{]}
are at \(U/t=4\), 8 and 12 on \(6\times6\) lattices {[}22, Sec.~II.2.1{]};
the weak-coupling coefficients derived here do not supply a quantitative
comparison at these couplings. Extending the finite-\(U\) comparison of
Sec.~8 with common-density control chains (or interpolation in \(\mu\)) and
finer \(\Delta\tau\) would turn it into a fixed-density statement in the
continuous-time limit. A future comparison with the SU(N) TPSC
construction announced in {[}20{]} could test its \(U\to0\) coefficients.

\begin{samepage}
\section*{Data Availability}
The full-precision benchmark table, a script for recomputing the
finite-temperature benchmarks, and a README are included as arXiv
ancillary files. The complete archive will be made publicly available
in a repository with a persistent identifier upon journal publication. The archive contains the
benchmark CSV, the numerical data for Figs.~\ref{fig:grid} and
\ref{fig:dmft}, plotting scripts, and a checker for the finite-temperature
benchmarks, together with the finite-lattice boundary data and
their numerical check for Table~\ref{tab:weak-twist}. It also contains
signed per-sweep DQMC measurements,
per-chain diagnostics, and analysis scripts for the comparisons in
Tables~\ref{tab:finite} and \ref{tab:broad-batch}.

\end{samepage}

\section*{Conflicts of Interest}
The author declares no competing interests.

\section*{Acknowledgments}\label{acknowledgments}
\addcontentsline{toc}{section}{Acknowledgments}

The author defined the direction and scope of this work. AI tools based
on large language models were used at several stages of the work. The
author takes full responsibility for the content.

\section*{Appendix A: flavor-channel
normalization}\label{appendix-a-flavor-channel-normalization}
\addcontentsline{toc}{section}{Appendix A: flavor-channel
normalization}

The thesis ``spin'' susceptibility {[}19, Eq. A.26{]} is
\(\chi_{\rm sp}\equiv N(N-1)\,[\chi_{\sigma\sigma}-\chi_{\sigma\ne\tau}]\),
equivalently \(\sum_{a<b}\langle[n_a(1)-n_b(1)][n_a(2)-n_b(2)]\rangle\)
in the symmetric state, so \[
\chi_{\rm sp}=N(N-1)\,\chi_{\rm adj}.
\] For SU(2), with \(S^z=(n_\uparrow-n_\downarrow)/2\),
\(\chi_{\rm sp}=2\chi_{\rm adj}=4\chi_{S^z}\). Two limits check the
correspondence: at \(U=0\), \(\chi_{\rm sp}\to N(N-1)\chi_0\); at high
\(T\), \(a_0\to\beta n(1-n)\) and
\(\chi_{\rm sp}\to N(N-1)\beta n(1-n)\).

\section*{Appendix B: numerical notes on the benchmark
table}\label{appendix-b-numerical-notes-on-the-benchmark-table}
\addcontentsline{toc}{section}{Appendix B: numerical notes on the
benchmark table}

\begin{itemize}
\tightlist
\item
  The \(T\to0\) entries in Sec.~4 use
  \(T/t=0.1,0.07,0.05\) on \(L=256\), \(0.035,0.025\) on \(L=512\),
  and \(0.018,0.0125\) on \(L=1024\). The primary fit is
  \(a+bT+cT^2\) on all seven points. The sensitivity estimate uses
  alternative windows and fit forms, including linear-\(T\) and
  \(T^2\ln T\) terms. At
  \(n_\sigma=0.40\) (near the van Hove filling) the reported systematic
  spread is about 2.0\% for \(s_\chi\) and 0.24\% for \(S_3\), and the
  main value is pulled by the higher-\(T\) points; for \(s_\chi\), fits
  restricted to the lowest points give the same two digits.
\item
  The direct finite-\(T\) entries use \(L=128\).
  The imaginary-time sums for \(s_\chi\) and \(S_2\) use 12
  Gauss--Legendre nodes per panel, with the panel width doubling
  from \(1/(16t)\) at \(\tau=0\) toward \(\beta/2\).
  For \(S_3\), a Filon-type transform of the free bubble gives
  the Matsubara sum through
  \(\ell_{\rm max}=\max(24,\lceil30t/(2\pi T)\rceil)\)
  with an analytic high-frequency tail. At \(T/t=0.5\), doubling
  the cutoff from 24 to 48 positive frequencies changes \(S_3\)
  by less than \(3\times10^{-10}\) in relative terms at all eight
  fillings. For \(a_0\) we use the direct momentum sum.
\item
  The finite-temperature route for the mass and exchange decomposition
  in Sec.~5 uses the same temperature and lattice-size schedule,
  12 nodes per time panel, and the same primary quadratic fit.
\item
  For the six finite-lattice cases in Table~\ref{tab:weak-twist}, we
  check the Matsubara cutoff and the step of a five-point density
  difference at fixed \(n_b=n_\sigma\) in
  Eq.~\eqref{eq:fixed-density-free-energy}. An independent
  imaginary-time sum reproduces the tabulated coefficients.
\item
  Independent checks of the analytic structure: exact diagonalization of
  a \(2\times2\) cluster for \(N=2,3,4\), built directly from \(H\) with
  \(\mu\) retuned at each \(U\), reproduces the \(O(U^2)\) coefficients
  of \(D\) including the \((N-2)S_3\) structure; this validates the
  cluster counting of the distinct-flavor contributions.
\end{itemize}

\section*{Appendix C: checks for Sec.~7 and
Sec.~8}\label{appendix-c-checks-for-7-and-8}
\addcontentsline{toc}{section}{Appendix C: checks for Secs.~7 and 8}

\textbf{Numerical methods.} The coefficient tables use numerical
sums and low-temperature fits as described in Appendix B. For finite
coupling we evaluate the TPSC sum rule for the same lattice as the
signed DQMC measurements. Alternative implementations test the
numerical estimators as described below. AI assistance was used in
implementing and checking the finite-lattice calculations and in the
statistical analysis of the DQMC data.

\textbf{DMFT (Sec.~7).} The exact and DMFT coefficients come from the same
set of bubbles. Independent checks are brute-force Lindhard sums, an
independent re-implementation for two cells (\(n_\sigma=0.25\),
\(T=0.5\) and \(n_\sigma=0.05\), \(T=0.25\); relative difference from
the main values \(\le3.5\times10^{-8}\)), and explicit DMFT iterations
at small \(U\) in two cells, where the fitted \((N-1)\) coefficient
agrees with the expansion to \(2\times10^{-4}\) for the primary fit and
alternative fits differ by up to about 0.18\%.

\textbf{DQMC and TPSC (Sec.~8).} Each on-site flavor pair \((a,b)\)
at each time slice has an independent real, two-valued auxiliary field.
The Hubbard--Stratonovich identity is
\[
 e^{-\Delta\tau U n_a n_b}
 =\tfrac12 e^{-\Delta\tau U(n_a+n_b)/2}
   \sum_{s=\pm1}e^{\lambda s(n_a-n_b)},\qquad
 \cosh\lambda=e^{\Delta\tau U/2}.
\]
Absorbing the one-body factor shifts the chemical potential to
\(\tilde\mu=\mu-U(N-1)/2\). We sample the absolute determinant weight and
use the signed ratio \(\langle s_{\rm w}O\rangle_{|w|}/
\langle s_{\rm w}\rangle_{|w|}\), with \(s_{\rm w}\) the sign of that weight.
The \(D\) estimator uses the equal-time Green function at the symmetric
Trotter cut. We stabilize products of time-slice propagators by
QR-based factorization, using a left/right scaled solve with column
pivoting for the two-size comparison (Table~\ref{tab:finite}). Green functions are
rebuilt every four or eight slices, depending on the chain.
After 200 warm-up sweeps per chain, we retain 2,100--16,000 measurement
sweeps per chain in the broader \(8\times8\) batch, and 5,700--37,600 per chain in the
two-size comparison. The archive gives the counts and stabilization
intervals for each chain.

The broader \(8\times8\) batch uses 14 chains (Table~\ref{tab:broad-batch}). We choose the largest power-of-two bin size with at least
16 complete bins per chain and omit the terminal incomplete bin. The
archive file \texttt{dqmc\_chains.csv} lists each chain's full-sweep
mean sign, retained-sweep mean sign, bin size, complete-bin count,
and per-flavor density estimated from retained signed sweeps. The
mean signs across the three \(U/t=3\), \(N=3\) chains at target
\(1/3\) are 0.561, 0.573, and 0.581 (full-sweep averages). The
paired measured-density differences for the three target-\(1/3\)
rows in Table~\ref{tab:broad-batch} are \(+0.00131\), \(-0.00040\), and
\(+0.00332\). In the pooled row the density for each \(N\) is
inverse-variance combined using its own jackknife error.

The stability screen excludes chains with maximal Green-function
propagation error above \(10^{-4}\) or an instability flag. The
paired results in Table~\ref{tab:broad-batch} cover \(U/t=2,3\), for
which both flavor counts passed the screen. Chain diagnostics and
exclusion records are in the archive.
The signed estimates and SEs in Tables~\ref{tab:finite} and
\ref{tab:broad-batch} were independently recomputed from the archived
per-sweep data for 32 chains. The TPSC solver was validated against
complex Lindhard sums, the sum rule, and Matsubara truncation to the
\(10^{-14}\) level on 18 stable chains, comprising the 14 chains in
Table~\ref{tab:broad-batch}, two additional \(L=12\) test chains, and
two \(U/t=4\), \(N=2\) test chains. The DQMC
estimators were checked against exact Trotter diagonalization with full
auxiliary-field enumeration on \(L=2\) to \(9\times10^{-16}\).

For the two-size comparison (Table~\ref{tab:finite}), we analyze seven chains at
\(L=8\) and eleven at \(L=12\), with at least two independent chains
per flavor count and time step except \(L=8\), \(N=2\) at
\(t\Delta\tau=0.1\), where there is one. Equal-length complete bins
are pooled within each \(N\), retaining at least eight bins per chain
and 32 per pool. The centers use the coarsest tested bins. The joint
jackknife recomputes the DQMC response and propagates the density and
pair-correlator inputs to TPSC using implicit derivatives of the sum
rule. For each reported quantity and each \(N\), we take the largest
estimated SE over the scanned bin sizes. We combine the two flavor-sector
estimates of the SE in quadrature. The
archive records measured densities, sweep counts, mean signs and the
coarsest bins for each \(N\), size and time step.

\textbf{Broader \(8\times8\) comparison.} For the standard TPSC pair
correlator we define
\(\Delta D_{\rm resid}=\Delta(D_{\rm TPSC}-D_{\rm DQMC})\).

\begin{table}[!htbp]
\centering
\caption{Paired \(N=2\to3\) changes from DQMC and TPSC on the \(8\times8\) lattice at \(T/t=0.25\). Parentheses give one estimated SE.}\label{tab:broad-batch}
\begin{tabular}{@{}
  >{\raggedright\arraybackslash}p{(\linewidth - 12\tabcolsep) * \real{0.075}}
  >{\raggedright\arraybackslash}p{(\linewidth - 12\tabcolsep) * \real{0.105}}
  >{\raggedright\arraybackslash}p{(\linewidth - 12\tabcolsep) * \real{0.132}}
  >{\raggedright\arraybackslash}p{(\linewidth - 12\tabcolsep) * \real{0.170}}
  >{\raggedright\arraybackslash}p{(\linewidth - 12\tabcolsep) * \real{0.170}}
  >{\raggedright\arraybackslash}p{(\linewidth - 12\tabcolsep) * \real{0.170}}
  >{\raggedright\arraybackslash}p{(\linewidth - 12\tabcolsep) * \real{0.178}}@{}}
\toprule\noalign{}
\begin{minipage}[b]{\linewidth}\raggedright
\(U/t\)
\end{minipage} & \begin{minipage}[b]{\linewidth}\raggedright
\(t\Delta\tau\)
\end{minipage} & \begin{minipage}[b]{\linewidth}\raggedright
target \(n_\sigma\)
\end{minipage} & \begin{minipage}[b]{\linewidth}\raggedright
\(\Delta R\), DQMC
\end{minipage} & \begin{minipage}[b]{\linewidth}\raggedright
\(\Delta R\), TPSC with DQMC \(D\)
\end{minipage} & \begin{minipage}[b]{\linewidth}\raggedright
\(\Delta R_{\rm resid}\)
\end{minipage} & \begin{minipage}[b]{\linewidth}\raggedright
\(\Delta D_{\rm resid}\), standard TPSC
\end{minipage} \\
\midrule\noalign{}
2 & 0.1 & 0.2 & \(-0.033(13)\) & \(-0.02280(32)\) & \(+0.010(13)\) &
\(-0.001165(17)\) \\
2 & 0.1 & 1/3 & \(+0.005(11)\) & \(-0.03319(18)\) & \(-0.039(11)\) &
\(-0.005754(31)\) \\
3 & 0.1 & 0.2 & \(-0.019(28)\) & \(-0.02255(53)\) & \(-0.003(28)\) &
\(-0.001649(23)\) \\
3 & 0.1 & 1/3 & \(+0.032(16)\) & \(-0.05289(18)\) & \(-0.085(16)\) &
\(-0.009368(30)\) \\
3 & 0.05 & 0.2 & \(-0.010(31)\) & \(-0.03142(71)\) & \(-0.021(31)\) &
\(-0.001611(22)\) \\
3 & 0.05 & 1/3 & \(+0.072(29)\) & \(-0.05178(26)\) & \(-0.124(29)\) &
\(-0.009560(43)\) \\
\bottomrule
\end{tabular}
\end{table}

The \(U/t=3\),
\(t\Delta\tau=0.1\), \(n_\sigma=1/3\) target uses two chains per
\(N\); each other estimate uses one chain. Within a chain the signed
delete-bin samples of \(n_\sigma\), \(D\), and \(\chi_{\rm adj}\) share
the same bins and signed denominator. A finite-difference Jacobian
propagates their uncertainty, including the density dependence of the
free denominator. The SE of Eq.~\eqref{eq:finite-residual} uses differences
on the same leave-one-bin-out replicates. For \(\Delta D_{\rm resid}\),
the same signed samples propagate \(n_\sigma\) through
\(D_{\rm std}(n_\sigma)\) and give the corresponding \(D_{\rm DQMC}\);
the \(D\) residual is formed on each common replicate. Each observable
or residual is combined within \(N\) using its own inverse-variance
weights, then the two \(N\) errors are combined in quadrature.

At target \(n_\sigma=1/3\), the DQMC changes have positive central
values and the residuals are negative by 3.44, 5.35, and 4.32 SEs
in the order shown. At \(U/t=2\), common bin sizes across the chains
give 3.14--3.26 SEs, and the two chain halves differ by 1.74 SEs.
The DQMC changes themselves lie within three estimated SEs of zero in
all six rows. At target \(n_\sigma=0.2\) the residual is unresolved.

In all six pairs, standard TPSC overestimates the DQMC \(D\) at \(N=2\)
and underestimates it at \(N=3\); thus \(\Delta D_{\rm resid}\) is
negative in every row. The underestimate at \(N=3\) is consistent
with the finite-coupling observation reported in {[}19, pp.~242--243{]}.

\clearpage
\section*{References}\label{references}
\addcontentsline{toc}{section}{References}

\begingroup
\small
\setlength{\parskip}{2pt plus 0.6pt minus 0.4pt}

{[}1{]} S.-K. Yip, B.-L. Huang, and J.-S. Kao, \emph{Theory of SU(N) Fermi
liquids}, Phys. Rev.~A 89, 043610 (2014), arXiv:1312.6765.

{[}2{]} N. Kaiser, \emph{Particle-hole ring diagrams for fermions in two
dimensions}, Ann. Phys. 350, 549 (2014), arXiv:1408.6707.

{[}3{]} C. Wellenhofer, C. Drischler, and A. Schwenk, \emph{Effective field
theory for dilute Fermi systems at fourth order}, Phys. Rev.~C 104,
014003 (2021), arXiv:2102.05966.

{[}4{]} R. Sakano, T. Fujii, and A. Oguri, \emph{The Kondo crossover in shot
noise of a single quantum dot with orbital degeneracy}, Phys. Rev.~B 83,
075440 (2011), arXiv:1011.2343.

{[}5{]} T. Fujiwara, S. Yamamoto, and Y. Ishii, \emph{Generalization of the
iterative perturbation theory and metal--insulator transition in
multi-orbital Hubbard bands}, J. Phys. Soc. Jpn. 72, 777 (2003),
arXiv:cond-mat/0211159.

{[}6{]} T. Saso, \emph{Iterative perturbation theory for strongly
correlated electron systems with orbital degeneracy}, J. Phys.: Condens.
Matter 13, L141 (2001), arXiv:cond-mat/0012130.

{[}7{]} H. Kontani, \emph{Generalized Kadowaki--Woods relation in heavy
fermion systems with orbital degeneracy}, J. Phys. Soc. Jpn. 73, 515
(2004), arXiv:cond-mat/0308484.

{[}8{]} M. Mariño and T. Reis, \emph{Resurgence and renormalons in the
one-dimensional Hubbard model}, SciPost Phys. 13, 113 (2022),
arXiv:2006.05131.

{[}9{]} H. Kontani and K. Yamada, \emph{Magnetic susceptibility of the
orbitally degenerate (J = 5/2) periodic Anderson model --- analysis on
the basis of the Fermi liquid theory}, J. Phys. Soc. Jpn. 65, 172
(1996), arXiv:cond-mat/9602029.

{[}10{]} G. Tréglia, F. Ducastelle, and D. Spanjaard, \emph{Perturbation
treatment of correlations in transition metals}, J. Phys. (Paris) 41,
281 (1980).

{[}11{]} E. Kozik, \emph{Combinatorial summation of Feynman diagrams},
Nat. Commun. 15, 7916 (2024), arXiv:2309.13774.

{[}12{]} C. Hofrichter, L. Riegger, F. Scazza, M. Höfer, D. R. Fernandes, I. Bloch, and S. Fölling, \emph{Direct probing of the Mott
crossover in the SU(N) Fermi-Hubbard model}, Phys. Rev.~X 6, 021030
(2016), arXiv:1511.07287.

{[}13{]} A. C. Hewson, \emph{Renormalized parameters and perturbation
theory in dynamical mean-field theory for the Hubbard model}, Phys.
Rev.~B 94, 195152 (2016), arXiv:1608.01809.

{[}14{]} F. Krien, E. G. C. P. van Loon, M. I. Katsnelson, A. I. Lichtenstein, and M. Capone, \emph{Two-particle Fermi liquid parameters at
the Mott transition: Vertex divergences, Landau parameters, and
incoherent response in dynamical mean-field theory}, Phys. Rev.~B 99,
245128 (2019), arXiv:1811.00362.

{[}15{]} P. A. Frigeri, C. Honerkamp, and T. M. Rice, \emph{Landau-Fermi
liquid analysis of the 2D t-t′ Hubbard model}, Eur. Phys. J. B 28, 61
(2002), arXiv:cond-mat/0204380.

{[}16{]} G. Lhoutellier, R. Frésard, and A. M. Oleś, \emph{Fermi-liquid
Landau parameters for a nondegenerate band: Spin and charge
instabilities in the extended Hubbard model}, Phys. Rev.~B 91, 224410
(2015), arXiv:1503.05544.

{[}17{]} A. Yoshimori, \emph{Perturbation analysis on orbital-degenerate
Anderson model}, Prog. Theor. Phys. 55, 67 (1976).

{[}18{]} Y. M. Vilk and A.-M. S. Tremblay, \emph{Non-perturbative
many-body approach to the Hubbard model and single-particle pseudogap},
J. Phys. I France 7, 1309 (1997), arXiv:cond-mat/9702188.

{[}19{]} H. Schlömer, \emph{Exploring the low-temperature regime of doped
Hubbard models: Theoretical insights leveraging quantum simulation},
doctoral dissertation, LMU Munich (2025),
https://edoc.ub.uni-muenchen.de/35173/, Sec.~11.4 and Appendix A.2.

{[}20{]} J. Stepp, H. Schloemer, V. Sharma, A. Bohrdt, F. Grusdt, and K. Hazzard, \emph{Pseudogap in the SU(N) Fermi-Hubbard model and the
Two-Particle Self-Consistent approach}, DAMOP 2026, abstract R11.8 (4
June 2026).

{[}21{]} J. B. Profe, Y. Yan, K. Zantout, P. Werner, and R. Valentí,
\emph{Multi-orbital two-particle self-consistent approach --- strengths
and limitations}, SciPost Phys. 19, 026 (2025), arXiv:2410.00962.

\begin{samepage}
{[}22{]} E. Ibarra-García-Padilla, S. Dasgupta, H.-T. Wei, S. Taie, Y. Takahashi, R. T. Scalettar, and K. R. A. Hazzard, \emph{Universal
thermodynamics of an SU(N) Fermi-Hubbard model}, Phys. Rev.~A 104,
043316 (2021), arXiv:2108.04153.\par
\end{samepage}

{[}23{]} N. Martin, C. Gauvin-Ndiaye, and A.-M. S. Tremblay,
\emph{Nonlocal corrections to dynamical mean-field theory from the
two-particle self-consistent method}, Phys. Rev.~B 107, 075158 (2023),
arXiv:2211.01919.

{[}24{]} C. Gauvin-Ndiaye, C. Lahaie, Y. M. Vilk, and A.-M. S. Tremblay,
\emph{Improved two-particle self-consistent approach for the single-band
Hubbard model in two dimensions}, Phys. Rev.~B 108, 075144 (2023),
arXiv:2305.19219.

\par\endgroup

\end{document}